\documentclass{svproc}

\usepackage{url}

\usepackage{graphicx}
\usepackage{amsmath}
\usepackage{amssymb}
\usepackage{booktabs}
\usepackage{tabularx}

\usepackage{float}
\usepackage{enumitem}
\usepackage{threeparttable}

\newcommand{\tablenote}[1]{%
  \par\vspace{1.5ex}%
  {\footnotesize\raggedright\textit{Note:} #1\par}}

\newcommand{\code}[1]{\texttt{\small #1}}

\begin{document}
\mainmatter              

\title{Millisecond Retrieval, Second-Scale Answers: Measuring and Reducing Latency in Hybrid Document--Tabular RAG}

\titlerunning{Millisecond Retrieval, Second-Scale Answers}

\author{Marawan Yakout\inst{1}, Tannistha Maiti\inst{2}}

\authorrunning{Yakout et al.}

\tocauthor{Marawan Yakout, Tannistha Maiti}

\institute{University of London, London, United Kingdom,\\
\email{mmyay1@student.london.ac.uk, yakout@marawan.net}\\
\and
 Deepkapha AI Lab, Assen, The Netherlands\\
\email{tannistha.maiti@deepkapha.com}}

\maketitle

\begin{abstract}
We measure where the response time of a hybrid retrieval-augmented generation
(RAG) system goes, and reduce it. \emph{Moqtarineen}, whose name means
\emph{coupled} or \emph{linked together} in Arabic, is a high-performance Rust
engine that routes each question to vector retrieval, to SQL analytics behind a
pluggable backend, or to both, followed by a cross-check of the document's
claim against the data. On a geoscience corpus, retrieval takes 7.33\,ms on
average and a complete answer 880 to 1{,}076\,ms. Under 1\,\% of latency is
retrieval, and the rest is sequential language-model round trips, each adding
403\,ms (95\,\% interval 362--449). A local lexical router that abstains when
evidence is weak decides 8 of 13 questions without a model call, which lowers
mean latency by 18.2\,\% (396\,ms per removed call in a paired test) with no
observed change in accuracy. Running independent calls concurrently lowers
median latency by 16 to 26\,\% on cross-checks and from 1{,}064 to 718\,ms on
model-routed analytics questions, the latter at 17\,\% more tokens when the
local router runs first. On 159 held-out questions written without access to
the system, the router's precision is 86\,\% (73--94) for its first version and
100\,\% (90--100) for its second. Under identical conditions, a document-only
RAG answers none of 20 analytics requests, while the hybrid system answers all
20 at 2.2 times the median latency. Its median latency is also 8.5\,\% lower
than that of a model-routed hybrid of the same accuracy.
\end{abstract}

\newpage

\section{Introduction}
\label{sec:intro}

A retrieval-augmented generation (RAG) system embeds a question, searches a
vector index, and asks a language model to answer from what it
found~\cite{lewis2020rag}. A large literature improves the search half: better
encoders~\cite{karpukhin2020dpr,reimers2019sbert}, better
interaction~\cite{khattab2020colbert}, better conditioning on retrieved
passages~\cite{izacard2021fid}, and faster
indexes~\cite{johnson2019faiss,malkov2020hnsw}. On the system measured in this
paper, that half accounts for under 1\,\% of the response time. Over 99\,\% is
spent waiting on round trips that run one after another, where a round trip is
one request to the language-model provider and the retrieval of its
response. \newline

This paper measures the latency of a working hybrid RAG system stage by stage,
and evaluates three ways of reducing it. The system, \emph{Moqtarineen}, is a
single Rust binary that answers questions over a corpus that mixes prose with
tables, and this mixture makes routing necessary. ``What is the maximum vug
area?'' (a vug is a small cavity in rock) has an exact answer that no passage
of the corpus states. It is the output of \code{SELECT max(area\_cm2)}, and a
vector index can find text that resembles the question but cannot compute a
maximum. \newline

The system therefore has two engines and a router that decides which one a
question needs. A third path serves questions that assert something checkable.
A claim derived from the documents is compared with the table that can
contradict it, and the result is \emph{Confirmed}, \emph{Contradicted}, or
\emph{NotApplicable} (Figure~\ref{fig:arch}). We test the hypothesis that the
response time of such a pipeline is set by the number of model round trips that
wait on one another. If so, removing a round trip, or running it alongside
another, lowers latency without changing the answer.

{\setlength{\intextsep}{4pt}
 \setlength{\abovecaptionskip}{4pt}
\begin{figure}[!htbp]
\centering
\includegraphics[width=\textwidth,height=0.4\textheight,keepaspectratio]{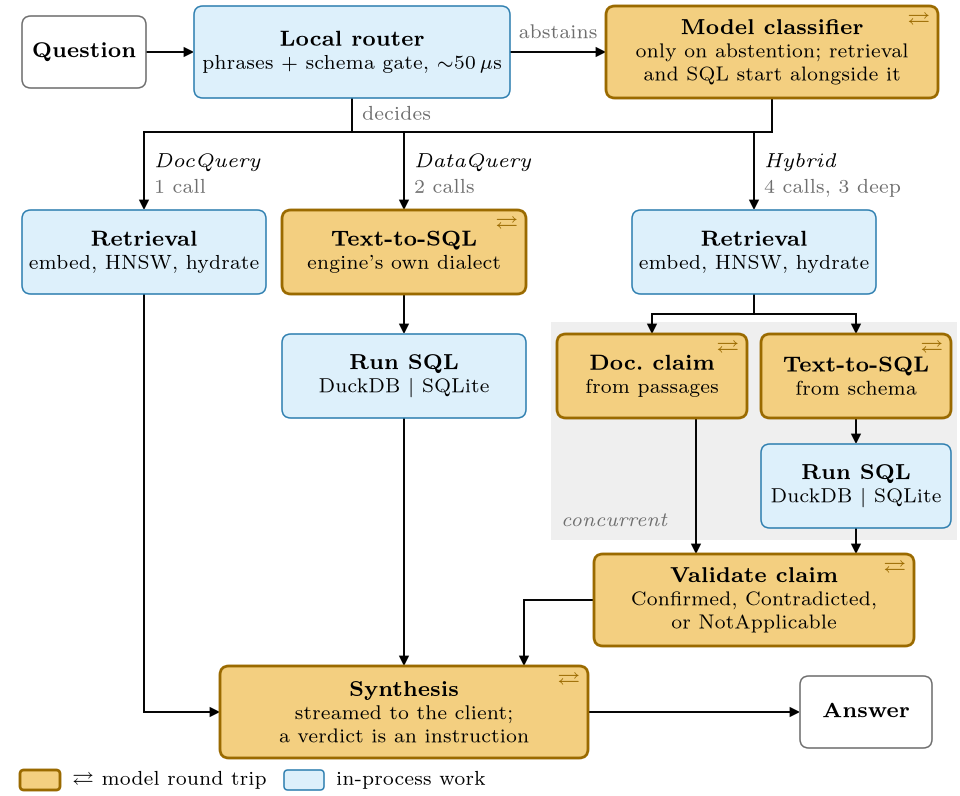}
\caption{The RAG architecture.}
\label{fig:arch}
\end{figure}}

\subsection{Research Questions}

\begin{enumerate}[label=\textbf{RQ\arabic*.}, ref=RQ\arabic*, leftmargin=*]
\item Where does the response time of this pipeline go? \label{rq:time}
\item Can the routing decision be made locally, without a model call, and
      without changing which branch is chosen or what is answered? \label{rq:routing}
\item Which of the remaining sequential model calls can run concurrently,
      and at what cost? \label{rq:concurrency}
\item Do the results hold under a different analytics engine, a corpus
      from another field, and questions written without access to the system? \label{rq:generality}
\item How does the complete system compare, under identical conditions,
      with a document-only RAG and with a hybrid that is routed by a model? \label{rq:comparison}
\end{enumerate}

\subsection{Contributions}

\begin{enumerate}
\item \textbf{A stage-by-stage latency measurement} of a hybrid
document--tabular RAG system, in which retrieval is under 1\,\% of end-to-end
time and latency is well predicted by the number of sequential model round
trips (Section~\ref{sec:budget}).

\item \textbf{An abstaining local router} that removes the routing round trip
where phrasing and schema make the branch clear and defers to a model
classifier where they do not (Sections~\ref{sec:selective} and~\ref{sec:ab}).

\item \textbf{Two concurrency optimisations with their costs.} Overlapping
independent calls removes one sequential round trip from the cross-check branch
at no token cost, and speculative text-to-SQL removes one from model-routed
analytics questions at a cost in tokens (Section~\ref{sec:concurrency}).

\item \textbf{An evaluation on 159 held-out questions and against two reference
architectures}, a document-only RAG and a model-routed hybrid, under identical
conditions (Sections~\ref{sec:heldout} and~\ref{sec:architectures}).
\end{enumerate}

\section{Related Work}
\label{sec:related}

Retrieval-augmented generation~\cite{lewis2020rag} builds on dense passage
retrieval~\cite{karpukhin2020dpr} and sentence-level dual
encoders~\cite{reimers2019sbert}. Fusion-in-Decoder generates from many
retrieved passages~\cite{izacard2021fid}, late interaction improves ranking at
reduced cost~\cite{khattab2020colbert}, and surveys describe a wide design
space~\cite{gao2023ragsurvey}. These studies usually measure cost as retrieval
cost, which is a small part of the response time in the pipeline measured here.
Questions over tables are answered by generating a query instead of retrieving
passages~\cite{pasupat2015wikitablequestions,zhong2017seq2sql,yu2018spider},
and benchmarks that combine tables with text show that hybrid questions are
hard to answer~\cite{chen2020hybridqa,chen2021finqa,talmor2021multimodalqa}.
This paper addresses the question that comes first: which engine should run,
what that decision costs, and whether the cost can be avoided. Generated
answers can be fluent, confident, and wrong~\cite{ji2023hallucination}, so the
cross-check stage tests a numeric claim from the documents against a table that
can contradict it. We grade answers with a model
judge~\cite{zheng2023judging} and deterministic value checks, following RAG
evaluation practice~\cite{es2024ragas}. \newline

The closest work decides, for each question, how much to retrieve or which
model to call. FLARE~\cite{jiang2023flare}, Self-RAG~\cite{asai2024selfrag},
and Adaptive-RAG~\cite{jeong2024adaptiverag} decide when or how much to
retrieve, and in all three a model makes that decision.
FrugalGPT~\cite{chen2024frugalgpt} and RouteLLM~\cite{ong2025routellm} choose
which model answers a query. Our router instead chooses which engine answers
and removes a call. It is a set of lexical rules that reads the ingested
schema, so a decision needs no model call, and when the rules are inconclusive
the router abstains and a model decides. Letting a classifier abstain is well
founded in selective
classification~\cite{chow1970reject,elyaniv2010selective,geifman2017selective},
but we found no use of it for routing inside a pipeline, where an abstention
costs one round trip and the user still receives an answer. LLMCompiler runs
independent tool calls in parallel to lower
latency~\cite{kim2024llmcompiler}, and our call overlap and speculative
text-to-SQL apply the same principle to a fixed pipeline.
Table~\ref{tab:design} compares these designs as their papers describe them,
and it says nothing about accuracy or speed.

\begin{table}[!htbp]
\centering
\caption{Design comparison with published systems, as described in their papers.}
\label{tab:design}
\footnotesize
\setlength{\tabcolsep}{4pt}
\begin{tabularx}{\textwidth}{l c c l >{\raggedright\arraybackslash}X c}
\toprule
\textbf{System} & \textbf{Text} & \textbf{SQL} & \textbf{Decides} &
\textbf{Decided by} & \textbf{Parallel} \\
\midrule
RAG~\cite{lewis2020rag} & Yes & No & Nothing & N/A & No \\
FLARE~\cite{jiang2023flare} & Yes & No & When to retrieve & Generating model & No \\
Self-RAG~\cite{asai2024selfrag} & Yes & No & When to retrieve & Generating model & No \\
Adaptive-RAG~\cite{jeong2024adaptiverag} & Yes & No & Retrieval strategy & Trained classifier & No \\
Seq2SQL~\cite{zhong2017seq2sql} & No & Yes & Nothing & N/A & No \\
FrugalGPT~\cite{chen2024frugalgpt} & No & No & Which model answers & Cascade scorer & No \\
RouteLLM~\cite{ong2025routellm} & No & No & Which model answers & Trained router & No \\
LLMCompiler~\cite{kim2024llmcompiler} & Tools & Tools & Which tools to call & Planner model & Yes \\
\midrule
This work & Yes & Yes & Text, table, or both & Lexical rules; model fallback & Yes \\
\bottomrule
\end{tabularx}

\vspace{0.5ex}
{\footnotesize\raggedright\textit{Note:} None of these systems was evaluated on our corpora.\par}
\end{table}

\section{System}
\label{sec:system}

\emph{Moqtarineen} is one Rust binary that exposes an HTTP API. The vector
index, the metadata store, and the analytics engine all run in the same
process, which keeps the non-model part of a request to a few milliseconds, and
the only external service is the language-model provider. \newline

An ingest worker extracts the text of PDFs, splits it into chunks of 512
characters, and embeds each chunk with
\code{all-MiniLM-L6-v2}~\cite{wang2020minilm,reimers2019sbert}. The vectors are
held in a FAISS index~\cite{johnson2019faiss} built as a hierarchical navigable
small world (HNSW) graph~\cite{malkov2020hnsw} under an L2 metric, and
retrieval returns five chunks. Tabular files are chunked row by row, with one
summary chunk that describes the columns. Prose and table rows are held in
separate indexes, a change made for the second corpus, because the rows of one
table are almost identical vectors and took every top place for questions about
the paper. \newline

The analytics engine sits behind an interface, so that it can be replaced. The
primary engine is DuckDB~\cite{raasveldt2019duckdb}, which loads each ingested
CSV file as an in-memory table. A second engine, SQLite, shares no engine code
with the first and is used to test that the results do not depend on the
engine. A generated statement is treated as untrusted, so it must be a single
read-only statement over the ingested tables, returns at most 200 rows, and is
stopped after ten seconds. \newline

The pipeline routes each question to one of three branches
(Figure~\ref{fig:arch}). \emph{DocQuery} is retrieval followed by synthesis, and
\emph{DataQuery} is text-to-SQL, execution on the analytics engine, and
synthesis. \emph{Hybrid} runs both paths, then a validation call that returns
\emph{Confirmed}, \emph{Contradicted}, or \emph{NotApplicable}, then synthesis.
With the model classifier included, the three branches make two, three, and
five model calls. Three pairs of stages can run concurrently, each controlled
by a setting. Retrieval can start alongside the model classifier, the
document-claim call of the \emph{Hybrid} branch can run alongside SQL
generation (call overlap), and SQL generation can start alongside the model
classifier (speculative text-to-SQL, Section~\ref{sec:concurrency}). The
latency reported throughout is the request duration, taken from a clock outside
the pipeline.

\section{The Selective Router}
\label{sec:selective}

The local router runs in process, before the model classifier. It returns
either a branch or an explicit abstention, and the model classifier decides
only when the router abstains. The router is cautious because the two outcomes differ in cost. An
abstention costs one round trip, which is what a model-only router spends on
every question. A wrong decision sends the question to the wrong engine, where
every later stage works correctly on the wrong branch and returns a fluent,
wrong answer.
\newline

\textbf{No tabular data.} If no tabular data is ingested, only the document
branch can answer, so the router returns \emph{DocQuery}. \newline

\textbf{Hybrid first.} Phrases such as \emph{check that against},
\emph{cross-check}, and \emph{a report claims} are almost always requests to
compare prose with data, so one match selects \emph{Hybrid}. \newline

\textbf{Weighted lexical scoring.} Otherwise the question is scored on two
vocabularies. Aggregation and measurement language (\emph{maximum},
\emph{average}, \emph{how many}) scores for the analytics branch, and
explanatory and bibliographic language (\emph{why}, \emph{et al.}) scores for
the document branch. Strong phrases weigh 2 and weak or ambiguous ones weigh 1,
and a branch wins only by a margin of at least 2. \newline

\textbf{Schema gate.} A win for the analytics branch is accepted only if the
question also names something that is likely to be in the ingested columns. A
counting question that names no column, such as one that counts results in a
publication, makes the router abstain. \newline

The phrase lists form a domain-neutral core of English for counting,
comparing, explaining, and cross-checking. Words that signal a branch only
within one field are kept in a \emph{pack}, a small file added to the core at
start-up, and the measurements on the first corpus use the core plus a
five-phrase geoscience pack. A setting selects \emph{auto} (local first, model
on abstention), \emph{llm} (always ask the model, which is the baseline of this
paper), or \emph{heuristic} (never ask the model). Version~1 of the router is
the procedure above, and it produced all results up to and including the first
held-out round. Version~2 adds rules for the misroutes
found in that round (Section~\ref{sec:heldout}). Version~3, the current one,
adds a rule that a vocabulary phrase must begin at the start of a word. It is
used in the speculation experiment of Section~\ref{sec:concurrency} and in
Section~\ref{sec:architectures}.

\section{Experimental Setup}
\label{sec:setup}

\subsection{Corpora and Questions}

The first corpus is three geoscience PDFs and one measurement table
(Table~\ref{tab:corpus}). The table holds 53 rows of vug measurements from a
single well. The second corpus is public and from an unrelated field. It
consists of the Palmer penguins table~\cite{horst2020palmerpenguins} (344 rows,
eight columns) and the open-access study for which it was
collected~\cite{gorman2014penguins}. \newline

\begin{table}[!htbp]
\centering
\caption{The first corpus, small by design. Analytics values are computed
directly from the table, so they are exact.}
\label{tab:corpus}
\begin{tabular}{l r r}
\toprule
\textbf{Source} & \textbf{Size} & \textbf{Note} \\
\midrule
\code{0.pdf} & 25.4\,MB & crustal structure \\
\code{1.pdf} & 3.0\,MB & ophiolite stratigraphy \\
\code{2.pdf} & 1.6\,MB & basin geophysics \\
\code{9fdfc8e2\_vug\_detection.csv} & 53 rows & 5 columns, one well \\
\midrule
\multicolumn{3}{l}{Indexed: 4 documents, 2{,}956 chunks, 2{,}956 index vectors} \\
\bottomrule
\end{tabular}
\end{table}

Each corpus has a development set of thirteen questions in four categories.
Five data questions have answers that only the table holds, four document
questions have answers that only the documents hold, two hybrid questions ask
to check a claim against the table, and two negative questions have no answer
in either source. Each item carries the branch it requires, a regular
expression for the expected value, and a reference string for the judge. A
further 159 held-out questions were written by language-model agents with no
access to the system, in two rounds of 102 and 57 questions
(Section~\ref{sec:heldout}).

\subsection{Measurement and Grading}

Latency is wall-clock time around the request alone. Judge calls are never
inside the timer, and the first request of every run is a warm-up and is
discarded. Retrieval is also measured on its own, through an endpoint that
performs embedding, search, and metadata lookup with no model call. Two arms
run against the same corpus, index, storage, and model, and differ only in
routing. The \emph{baseline} arm routes every question through the model
classifier, and the \emph{selective} arm runs the local router first and uses
the model classifier on abstention. A latency difference between two arms is
interpreted only where the arms perform different work, because when both make
the same calls the difference measures provider variance. \newline

The model provider is Cerebras throughout, and it withdrew the first model
during the study, so the experiments of Sections~\ref{sec:budget}
and~\ref{sec:ab} use \code{gemma-4-31b} and all later experiments use
\code{gpt-oss-120b}. Latencies are therefore comparable only within one experiment.
In the experiments of Sections~\ref{sec:budget} and~\ref{sec:ab} every model
call ran in sequence, and the held-out and overlap experiments used an
unoptimised build of the binary. Answers are graded by a deterministic check,
which tests whether the expected value appears in the answer, and by a model
judge, which compares the answer with the reference and is the only grader of
negative items.

\section{Results}
\label{sec:results}

\subsection{Where the Response Time Goes (RQ1)}
\label{sec:budget}

Retrieval measured on its own, over 65 samples (five repeats of each
development question), has a mean of 7.33\,ms, a median of 5.59\,ms, and a 95th
percentile of 20.67\,ms. Table~\ref{tab:e2e} reports the latency of a complete
answer in both arms. A complete answer takes 147 times as long as retrieval in
the baseline arm and 120 times as long in the selective arm, so retrieval is
0.68\,\% and 0.83\,\% of the mean latency. The stage traces of the requests
give the same result, with all in-process work on the critical path (schema
lookup, retrieval, and SQL execution) at 0.53\,\% of total wall-clock time over
the 26 requests. \newline

\begin{table}[!htbp]
\centering
\caption{End-to-end latency over the development set (milliseconds).}
\label{tab:e2e}
\begin{tabular}{l r r r r r}
\toprule
\textbf{Arm} & \textbf{Mean} & \textbf{Median} & \textbf{Min} & \textbf{Max} & \textbf{p95} \\
\midrule
Baseline (model router) & 1075.9 & 1029.4 & 632.0 & 2099.9 & 1884.6 \\
Selective (local first) & 880.0 & 784.6 & 336.2 & 1554.8 & 1480.8 \\
\midrule
Reduction & 18.2\,\% & 23.8\,\% & --- & 26.0\,\% & 21.4\,\% \\
\bottomrule
\end{tabular}
\tablenote{Both arms use the same warm corpus and model. The 95th percentile
(p95) is the value at rank $\mathrm{round}(0.95\,(n-1)) + 1$, which for thirteen
requests is the second-slowest one.}
\end{table}

\begin{figure}[!htbp]
\centering
\includegraphics[width=\textwidth]{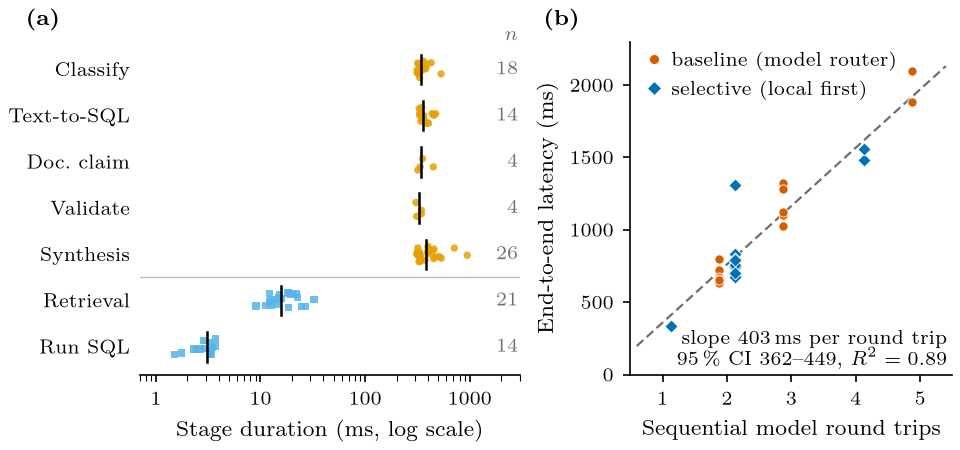}
\caption{Latency is a count of model round trips. (a)~Duration of each stage
executed by the timed requests. (b)~End-to-end latency against the number of
sequential round trips.}
\label{fig:anatomy}
\end{figure}

The remaining time is spent in model round trips, and the latency of a branch
follows their number. In the baseline arm, \emph{DocQuery} makes two calls and
has a mean latency of 690.7\,ms, \emph{DataQuery} makes three (1171.6\,ms), and
\emph{Hybrid} makes five (1992.3\,ms). Figure~\ref{fig:anatomy} shows the same
result from the stage traces. Model round trips took 306 to 947\,ms (median
345\,ms), while retrieval inside a request took 9.1 to 32.5\,ms and SQL
execution took under 4\,ms. A least-squares line through the 26 requests has a
slope of 403\,ms per round trip and $R^2 = 0.89$. The 95\,\% interval of the
slope is 362 to 449\,ms, from 10{,}000 bootstrap resamples of the thirteen
questions. In these runs each call also opened its own connection (about
85\,ms), so the slope includes connection set-up that the later experiments
avoid. In this pipeline, over 99\,\% of the response time is therefore spent in
sequential model round trips, and latency is well predicted by their number.

\subsection{Local Routing (RQ2)}
\label{sec:ab}

On the development set of the first corpus, the local router decides 8 of the
13 questions and defers 5, and it is right on all 8. Seven of these decisions
come from the domain-neutral core and the eighth from the geoscience pack,
which was written with these questions in mind. The selective
arm therefore makes 29 model calls where the baseline makes 37, which is
21.6\,\% fewer. Accuracy is identical in the two arms, which both answer all 13
questions correctly, choose the right branch for all 11 questions that have a
required branch, and return both cross-check verdicts correctly. In
Table~\ref{tab:e2e} the selective arm has a mean latency 18.2\,\% lower and a
median latency 23.8\,\% lower than the baseline. \newline

The two arms of Table~\ref{tab:e2e} ran one after the other, so their
difference includes provider drift, that is, changes in the provider's speed
over time. In a paired A/B test, every question was asked through both arms
against the same warm server, alternating, and mean latency fell by 23.9\,\%
(from 1054.4 to 802.1\,ms). Table~\ref{tab:decomp} splits the thirteen pairs by
whether a round trip was removed. Where a call was removed, the mean saving is
395.6\,ms (95\,\% bootstrap interval 263 to 531\,ms over the eight pairs),
which is the cost of one round trip to this provider and lies inside the
interval of the slope above. Where both arms made the same calls, the mean
difference is 23.1\,ms and the range includes zero, which gives an estimate of
provider variance. The two arms chose the same branch in all thirteen pairs, so
the saving does not come from answering a different question.

\begin{table}[!htbp]
\centering
\caption{The paired A/B test split by whether a round trip was removed. Values
are the saving per pair, baseline minus selective (milliseconds).}
\label{tab:decomp}
\begin{tabular}{l r r r r r}
\toprule
\textbf{Pairs} & \textbf{n} & \textbf{Mean} & \textbf{Median} & \textbf{Min} & \textbf{Max} \\
\midrule
Round trip removed & 8 & 395.6 & 373.1 & 28.5 & 770.5 \\
Identical work & 5 & 23.1 & 35.3 & $-60.2$ & 149.8 \\
\bottomrule
\end{tabular}
\end{table}

\subsection{Concurrent Model Calls (RQ3)}
\label{sec:concurrency}

\textbf{Call overlap.} The \emph{Hybrid} branch makes five calls, which are
classification, SQL generation, the statement of the document's claim,
validation, and synthesis. Generating SQL needs only the schema, and stating
the claim needs only the retrieved passages, so we ran these two calls
concurrently and changed nothing else. With local routing in both arms, the
branch is four calls deep in sequence and three when the calls overlap. On the
two hybrid questions of the first corpus, with twelve samples per arm and the
arms alternated, mean latency fell from 1455.2 to 1079.8\,ms (25.8\,\%) and
median latency from 1320.6 to 975.3\,ms (26.2\,\%). Two repeats on the second
corpus gave median savings of 24.2\,\% and 16.3\,\%. The mean saving varied
more, from 5.0\,\% to 25.8\,\% over the three runs, because with twelve samples
per arm one slow provider response can move the mean. No verdict changed in any
sample, and the overlap costs no tokens, because no call changed except in when
it started. \newline

\textbf{Speculative text-to-SQL.} After the overlap, one sequential pair of
calls remains. When the local router abstains, the model classifier runs, and
SQL is generated only afterwards, if the branch needs the table. The SQL
generator reads only the question and the schema, so it can start alongside the
classifier, with its output discarded if the branch is \emph{DocQuery}.
Table~\ref{tab:speculation} reports this setting off and on. With every
question routed by the model, the median latency of analytics questions falls
from 1063.9 to 717.6\,ms, a reduction of 32.5\,\% or 346\,ms, which is about
one round trip. The other cells change by at most about 80\,ms. With the
setting on, the local router no longer answers analytics questions sooner than
the model router (a median paired difference of $-8$\,ms, against 326\,ms with
the setting off), although it still saves the classification call. \newline

The cost falls on the questions that do not need the table. Every deferred
document or negative question makes a text-to-SQL call whose result is
discarded, and usually waits for it. Over the graded passes, in which the local
router runs first, this is 22 more calls (120 to 142) and 16.6\,\% more tokens.
Only one of the thirteen questions is an analytics question that the local
router defers, so the median over all 52 requests did not change (734.6 against
737.3\,ms). Accuracy shows no change that these runs can attribute to the
setting. The verdicts are identical, and the judge accepted 47 of 52 answers
under both settings.

\begin{table}[!htbp]
\centering
\caption{Speculative text-to-SQL off and on: median latency (milliseconds) in
the router A/B test by category, and totals over the graded passes. One point per question per run, each the mean of two asks, on the second corpus
with DuckDB.}
\label{tab:speculation}
\setlength{\tabcolsep}{9pt}
\begin{tabular}{l r r r r r}
\toprule
 & & \multicolumn{2}{c}{\textbf{Model router}} & \multicolumn{2}{c}{\textbf{Local first}} \\
\textbf{Category} & \textbf{n} & \textbf{Off} & \textbf{On} & \textbf{Off} & \textbf{On} \\
\midrule
data & 10 & 1063.9 & 717.6 & 715.3 & 731.8 \\
doc & 8 & 702.2 & 757.6 & 669.6 & 724.1 \\
hybrid & 4 & 1454.5 & 1497.7 & 1082.7 & 1132.3 \\
negative & 4 & 740.9 & 739.7 & 707.5 & 789.0 \\
\midrule
\multicolumn{6}{l}{\emph{Graded passes, 52 requests per setting}} \\
Model calls & & \multicolumn{2}{r}{120 $\rightarrow$ 142} & & \\
Tokens & & \multicolumn{2}{r}{80{,}998 $\rightarrow$ 94{,}484} & & \\
Routed branch correct & & \multicolumn{2}{r}{44/44 $\rightarrow$ 43/44} & & \\
Expected value in answer & & \multicolumn{2}{r}{39/44 $\rightarrow$ 40/44} & & \\
Judge: answer correct & & \multicolumn{2}{r}{47/52 $\rightarrow$ 47/52} & & \\
Cross-check verdict correct & & \multicolumn{2}{r}{8/8 $\rightarrow$ 8/8} & & \\
\bottomrule
\end{tabular}
\end{table}

\subsection{Held-Out Evaluation and Transfer (RQ4)}
\label{sec:heldout}

The results above use twenty-six questions written by the system's authors. For
the held-out evaluation the system was frozen, and questions were then written
by independent language-model agents. Each agent was given a persona, the
corpus files, and the four category definitions, and was told nothing about the
router, its vocabulary, or its prompts. A second agent, also without access to
the system, recomputed every reference answer. Each question was put to the
pipeline once per engine, and a request that returned a server error was sent
again, up to three attempts in total. Table~\ref{tab:heldout} reports both
rounds with Wilson 95\,\% intervals~\cite{wilson1927}. \newline

In round~1 (102 questions, router version~1) the local router decided 49
questions, of which 44 have a required branch. It was wrong on 6 of those,
which is a precision of 86\,\% (73--94), and the model classifier was right on
all 44 deferred questions that have a required branch. Four of the six
misroutes asked to check a claim in words that the fixed phrases did not cover
(``does the dataset back that up?''). They went to \emph{DataQuery}, which
returned the right numbers but made no cross-check, and they explain the whole
gap between 14 and 18 correct verdicts. Version~2 adds rules for these cases,
so round~1 became development data for it. In round~2 (57 questions from four
new agents) the local router decided 35 questions and was right on all 33 that
have a required branch (90--100), and all eighteen cross-checks returned the
right verdict on the DuckDB arm. At least three recorded round-2 answers, two
of them verdicts, followed a failed first attempt, so asked strictly once the
DuckDB arm would show at most 46 of 49 correct branches and 16 of 18 correct
verdicts. In both rounds the weakest category was questions about documents,
where the expected value was in the answer 68\,\% and 56\,\% of the time.
\newline

\begin{table}[!htbp]
\centering
\caption{Accuracy on held-out questions (both corpora pooled, DuckDB arm).
Round~1 measures router version~1, round~2 version~2. Precision and the
classifier row cover questions with a required branch. Brackets are Wilson
95\,\% intervals.}
\label{tab:heldout}
\footnotesize
\begin{tabularx}{\textwidth}{>{\raggedright\arraybackslash}X l l}
\toprule
\textbf{Measure} & \textbf{Round 1 (102 questions)} & \textbf{Round 2 (57 questions)} \\
\midrule
Routed branch correct & 82/88 = 93\,\% (86--97) & 49/49 = 100\,\% (93--100) \\
\quad local router: coverage & 49/102 = 48\,\% (39--58) & 35/57 = 61\,\% (48--73) \\
\quad local router: precision & 38/44 = 86\,\% (73--94) & 33/33 = 100\,\% (90--100) \\
\quad model classifier, deferred questions & 44/44 = 100\,\% (92--100) & 16/16 = 100\,\% (81--100) \\
Cross-check verdict correct & 14/18 = 78\,\% (55--91) & 18/18 = 100\,\% (82--100) \\
Value correct, table questions & 47/47 = 100\,\% (92--100) & 25/29 = 86\,\% (69--95) \\
Value correct, document questions & 26/38 = 68\,\% (53--81) & 10/18 = 56\,\% (34--75) \\
\quad all questions, every pattern required & 68/85 = 80\,\% (70--87) & 34/47 = 72\,\% (58--83) \\
Judge: answer correct & 85/102 = 83\,\% (75--89) & 48/57 = 84\,\% (73--91) \\
Pipeline errors (three failed attempts) & 0 & 0 \\
\bottomrule
\end{tabularx}
\end{table}

The router and the engine interface were also tested on the development sets.
On the second corpus, the domain-neutral core of the router, which contains no
word of that field, decided 7 of the 13 development questions and was right on
all 7. SQLite gave the same branch, value, and verdict as DuckDB on every
development question that executes SQL, on both corpora. On held-out questions
the two engines differed on functions that one of them lacks, and the SQLite
arm returned fifteen of the eighteen round-2 verdicts correctly.

\subsection{Comparison with Two Reference Architectures (RQ5)}
\label{sec:architectures}

\begin{figure}[!htbp]
\centering
\includegraphics[width=\textwidth]{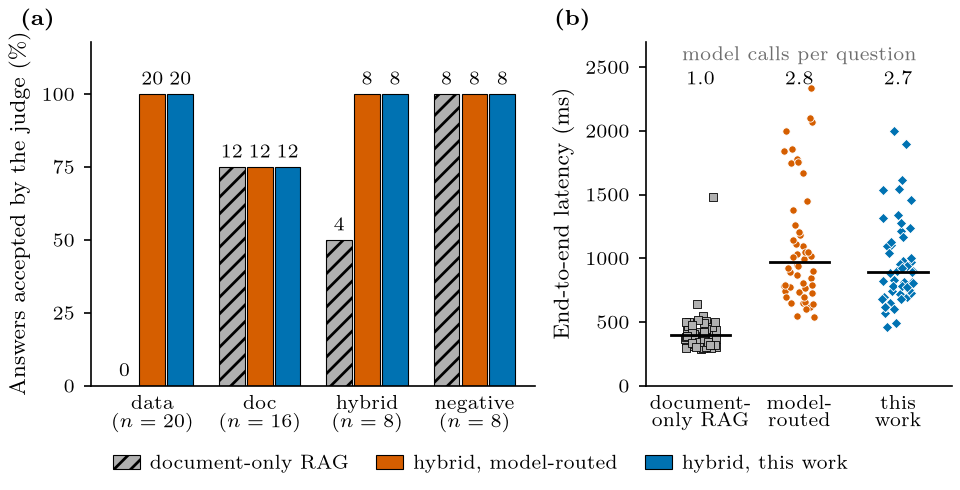}
\caption{Three architectures on the second corpus. (a)~Share of answers the
judge accepted, by category. (b)~End-to-end latency of every request, with bars marking medians.}
\label{fig:architectures}
\end{figure}

This section compares three architectures on the second corpus under identical
conditions, with one binary, the same questions, model, and machine, and with
the three configurations alternated twice, each from a fresh ingest with two
graded passes (52 requests per architecture). The \emph{document-only RAG} has
no analytics backend, so every question is answered by retrieval followed by
synthesis, which is the standard RAG design~\cite{lewis2020rag}, and the table
is still ingested as text. In the \emph{model-routed hybrid}, the model classifier
chooses the branch for every question and all model calls run in sequence. The
third architecture is this work, in which the local router runs first, with
call overlap and speculative text-to-SQL. Table~\ref{tab:architectures} and
Figure~\ref{fig:architectures} report the results. \newline

\begin{table}[!htbp]
\centering
\caption{Three architectures under identical conditions on the second corpus
(52 requests each). Accuracy counts answers the judge accepted, and latency is in milliseconds.}
\label{tab:architectures}
\begin{tabular}{l r r r}
\toprule
 & \textbf{Document-only} & \textbf{Hybrid,} & \textbf{Hybrid,} \\
\textbf{Measure} & \textbf{RAG} & \textbf{model-routed} & \textbf{this work} \\
\midrule
Answers accepted: data & 0/20 & 20/20 & 20/20 \\
Answers accepted: doc & 12/16 & 12/16 & 12/16 \\
Answers accepted: hybrid & 4/8 & 8/8 & 8/8 \\
Answers accepted: negative & 8/8 & 8/8 & 8/8 \\
Answers accepted: all & 24/52 & 48/52 & 48/52 \\
Cross-check verdict correct & 0/8 & 8/8 & 8/8 \\
Pipeline errors & 0 & 0 & 0 \\
\midrule
Model calls per question & 1.00 & 2.85 & 2.69 \\
Tokens, all requests & 48{,}209 & 96{,}397 & 92{,}893 \\
\midrule
End-to-end mean & 423.7 & 1104.6 & 959.8 \\
End-to-end median & 399.9 & 971.5 & 889.2 \\
\quad median, data & 456.2 & 1032.8 & 764.5 \\
\quad median, doc & 335.8 & 696.7 & 816.0 \\
\quad median, hybrid & 322.1 & 1928.9 & 1496.5 \\
\quad median, negative & 431.8 & 849.3 & 909.3 \\
\bottomrule
\end{tabular}
\end{table}

The document-only RAG is the fastest, with one model call per question and a
median latency of 399.9\,ms. It answers none of the 20 analytics asks, because
their answers are counts and aggregates over 344 rows, which the retrieval of
five chunks did not supply, and it makes no cross-check. Both hybrid
architectures answer all 20 analytics asks and return all 8 verdicts correctly,
at 2.2 to 2.4 times the median latency of the document-only RAG. On document
and negative questions the three architectures score the same (12 of 16 and 8
of 8). \newline

The two hybrids have the same accuracy, but this work makes 5.4\,\% fewer model
calls (140 against 148), uses 3.6\,\% fewer tokens, and cuts median latency by
8.5\,\% (889.2 against 971.5\,ms) and the mean by 13.1\,\%. The gain is uneven,
since median latency falls for questions that use the table, by 26.0\,\% for
analytics questions (764.5 against 1032.8\,ms) and by 22.4\,\% for cross-checks
(1496.5 against 1928.9\,ms). It rises for those that do not, by 17.1\,\% for
document questions (816.0 against 696.7\,ms) and by 7.1\,\% for negative ones
(909.3 against 849.3\,ms). Twenty of these 24 requests are deferred, so they
wait for the discarded SQL statement. The reference architectures are
configurations of this system, so the comparison changes only the architecture
(same retriever, prompts, model, and hardware), and it makes no comparison with
other implementations.

\section{Discussion and Limitations}
\label{sec:discussion}

The central measurement is 7.33\,ms of retrieval against 880\,ms for an answer.
Doubling the speed of retrieval on this system would change the response time
by less than half of one percent, while removing one model call from the common
path saved 395.6\,ms. This supports measuring each stage before
optimising, because the component that a field has learned to optimise and the
component that takes most of the response time can differ. In routing, an
abstention means only that a more expensive decision procedure runs, and the
user receives an answer either way, so a cautious router costs little. Speculation complements the local
router by lowering latency on the analytics questions it defers. In the present
implementation it also delays deferred questions that do not need the table,
and cancelling a speculative call as soon as the branch is known would remove
that delay. \newline

The evidence covers two small corpora, 185 questions of which 159 were held
out, and one provider, so the results show that the effects occur and can be
measured but do not establish rates. Both routing arms score 13/13 on the first
development set, which therefore cannot separate them on accuracy. Absolute
latencies are properties of one provider and one model at a particular hour,
while the number of round trips removed depends only on the system. The
reference architectures are this system with components switched off, and other
RAG implementations were not run on these corpora. The held-out questions were
written and checked by language-model agents, with no human check, and the
judge is the model that also answers. Router version~3 has not been run on new
held-out questions. PDF text is extracted without layout analysis, so a
two-column article is read across its columns, and one document question on the
second corpus went unanswered for this reason.

\section{Conclusion}
\label{sec:conclusion}

This paper measured a hybrid document--tabular RAG system stage by stage and
evaluated three ways of reducing its latency. Retrieval takes 7.33\,ms on
average while a complete answer takes 880 to 1{,}076\,ms, and the rest is
sequential model round trips, with latency growing by 403\,ms for each one
(RQ1). A local router that reads the ingested schema and abstains under
uncertainty removed 8 of 37 model calls and lowered mean latency by 18.2\,\%
with accuracy unchanged. Each removed round trip saved 395.6\,ms in a paired
test (RQ2). Overlapping the two independent calls of the cross-check
branch removed 16 to 26\,\% of that branch's median latency at no cost in
tokens or accuracy. Starting text-to-SQL alongside the classifier removed
346\,ms from the median of model-routed analytics questions, at 16.6\,\% more
tokens when the local router runs first (RQ3). On held-out questions the
router's precision was 86\,\% (73--94) for version~1 and 100\,\% (90--100) for
version~2 (RQ4). Under identical conditions, a document-only RAG answered none
of 20 analytics asks, a model-routed hybrid answered all 20 at a median latency
of 971.5\,ms, and the complete system was as accurate at 889.2\,ms with
5.4\,\% fewer model calls (RQ5). Future work is a larger and harder question
set, repeated A/B passes, layout-aware document extraction, and a pipeline that
cancels a speculative call the branch does not need. Two experiments on
portability also remain, one with an analytics engine that is remote or not SQL
and one with the router placed in front of a second RAG system.

\subsubsection*{Availability.} The system is closed source at the time of
writing, so the code, benchmark program, question sets, and result files are not
publicly available. The authors may release it as open source in the near
future. If so, it will be available at \url{https://github.com/MarawanYakout/Moqtarineen.git}. The
\textbf{second} corpus data is public~\cite{horst2020palmerpenguins,gorman2014penguins}.

\subsubsection*{Funding and competing interests.} This work received no
external funding. The authors have no competing interests to declare.

\begin{center}
\rule{0.4\textwidth}{0.4pt}
\end{center}

\newpage

\begingroup\raggedright

\endgroup


\begin{thebibliography}{99}

\bibitem{asai2024selfrag}
Asai, A., Wu, Z., Wang, Y., Sil, A., Hajishirzi, H.: Self-RAG: learning to
retrieve, generate, and critique through self-reflection. In: International
Conference on Learning Representations (ICLR) (2024).
\url{https://doi.org/10.48550/arXiv.2310.11511}

\bibitem{chen2021finqa}
Chen, Z., Chen, W., Smiley, C., Shah, S., Borova, I., Langdon, D., Moussa, R.,
Beane, M., Huang, T.-H., Routledge, B., Wang, W.Y.: FinQA: a dataset of numerical
reasoning over financial data. In: Conference on Empirical Methods in Natural
Language Processing (EMNLP) (2021).
\url{https://doi.org/10.18653/v1/2021.emnlp-main.300}

\bibitem{chen2024frugalgpt}
Chen, L., Zaharia, M., Zou, J.: FrugalGPT: how to use large language models
while reducing cost and improving performance. Transactions on Machine Learning
Research (2024).
\url{https://doi.org/10.48550/arXiv.2305.05176}

\bibitem{chen2020hybridqa}
Chen, W., Zha, H., Chen, Z., Xiong, W., Wang, H., Wang, W.: HybridQA: a dataset
of multi-hop question answering over tabular and textual data. In: Findings of
EMNLP (2020).
\url{https://doi.org/10.18653/v1/2020.findings-emnlp.91}

\bibitem{chow1970reject}
Chow, C.K.: On optimum recognition error and reject tradeoff. IEEE Transactions
on Information Theory \textbf{16}(1), 41--46 (1970).
\url{https://doi.org/10.1109/TIT.1970.1054406}

\bibitem{elyaniv2010selective}
El-Yaniv, R., Wiener, Y.: On the foundations of noise-free selective
classification. Journal of Machine Learning Research \textbf{11}, 1605--1641
(2010).
\url{https://jmlr.org/papers/v11/el-yaniv10a.html}

\bibitem{es2024ragas}
Es, S., James, J., Espinosa-Anke, L., Schockaert, S.: RAGAS: automated evaluation
of retrieval augmented generation. In: Conference of the European Chapter of the
Association for Computational Linguistics (EACL), System Demonstrations, pp.
150--158 (2024).
\url{https://doi.org/10.18653/v1/2024.eacl-demo.16}

\bibitem{gao2023ragsurvey}
Gao, Y., Xiong, Y., Gao, X., Jia, K., Pan, J., Bi, Y., Dai, Y., Sun, J., Wang,
M., Wang, H.: Retrieval-augmented generation for large language models: a
survey. arXiv preprint arXiv:2312.10997 (2023).
\url{https://doi.org/10.48550/arXiv.2312.10997}

\bibitem{geifman2017selective}
Geifman, Y., El-Yaniv, R.: Selective classification for deep neural networks. In:
Advances in Neural Information Processing Systems (NeurIPS) (2017).
\url{https://proceedings.neurips.cc/paper/2017/hash/4a8423d5e91fda00bb7e46540e2b0cf1-Abstract.html}

\bibitem{gorman2014penguins}
Gorman, K.B., Williams, T.D., Fraser, W.R.: Ecological sexual dimorphism and
environmental variability within a community of Antarctic penguins (genus
\emph{Pygoscelis}). PLoS ONE \textbf{9}(3), e90081 (2014).
\url{https://doi.org/10.1371/journal.pone.0090081}

\bibitem{horst2020palmerpenguins}
Horst, A.M., Hill, A.P., Gorman, K.B.: palmerpenguins: Palmer Archipelago
(Antarctica) penguin data. R package version 0.1.0 (2020).
\url{https://doi.org/10.5281/zenodo.3960218}

\bibitem{izacard2021fid}
Izacard, G., Grave, E.: Leveraging passage retrieval with generative models for
open domain question answering. In: Conference of the European Chapter of the
Association for Computational Linguistics (EACL) (2021).
\url{https://doi.org/10.18653/v1/2021.eacl-main.74}

\bibitem{jeong2024adaptiverag}
Jeong, S., Baek, J., Cho, S., Hwang, S.J., Park, J.C.: Adaptive-RAG: learning to
adapt retrieval-augmented large language models through question complexity. In:
Conference of the North American Chapter of the Association for Computational
Linguistics: Human Language Technologies (NAACL), pp. 7036--7050 (2024).
\url{https://doi.org/10.18653/v1/2024.naacl-long.389}

\bibitem{ji2023hallucination}
Ji, Z., Lee, N., Frieske, R., Yu, T., Su, D., Xu, Y., Ishii, E., Bang, Y.J.,
Madotto, A., Fung, P.: Survey of hallucination in natural language generation.
ACM Computing Surveys \textbf{55}(12), Article 248 (2023).
\url{https://doi.org/10.1145/3571730}

\bibitem{jiang2023flare}
Jiang, Z., Xu, F.F., Gao, L., Sun, Z., Liu, Q., Dwivedi-Yu, J., Yang, Y.,
Callan, J., Neubig, G.: Active retrieval augmented generation. In: Conference on
Empirical Methods in Natural Language Processing (EMNLP) (2023).
\url{https://doi.org/10.18653/v1/2023.emnlp-main.495}

\bibitem{johnson2019faiss}
Johnson, J., Douze, M., J\'{e}gou, H.: Billion-scale similarity search with GPUs.
IEEE Transactions on Big Data \textbf{7}(3), 535--547 (2021).
\url{https://doi.org/10.1109/TBDATA.2019.2921572}

\bibitem{karpukhin2020dpr}
Karpukhin, V., O\u{g}uz, B., Min, S., Lewis, P., Wu, L., Edunov, S., Chen, D.,
Yih, W.: Dense passage retrieval for open-domain question answering. In:
Conference on Empirical Methods in Natural Language Processing (EMNLP) (2020).
\url{https://doi.org/10.18653/v1/2020.emnlp-main.550}

\bibitem{khattab2020colbert}
Khattab, O., Zaharia, M.: ColBERT: efficient and effective passage search via
contextualized late interaction over BERT. In: ACM SIGIR Conference on Research
and Development in Information Retrieval (2020).
\url{https://doi.org/10.1145/3397271.3401075}

\bibitem{kim2024llmcompiler}
Kim, S., Moon, S., Tabrizi, R., Lee, N., Mahoney, M.W., Keutzer, K., Gholami,
A.: An LLM compiler for parallel function calling. In: International Conference
on Machine Learning (ICML). PMLR, vol.~235, pp. 24370--24391 (2024).
\url{https://proceedings.mlr.press/v235/kim24y.html}

\bibitem{lewis2020rag}
Lewis, P., Perez, E., Piktus, A., Petroni, F., Karpukhin, V., Goyal, N.,
K\"{u}ttler, H., Lewis, M., Yih, W., Rockt\"{a}schel, T., Riedel, S., Kiela, D.:
Retrieval-augmented generation for knowledge-intensive NLP tasks. In: Advances in
Neural Information Processing Systems (NeurIPS) (2020).
\url{https://proceedings.neurips.cc/paper/2020/hash/6b493230205f780e1bc26945df7481e5-Abstract.html}

\bibitem{malkov2020hnsw}
Malkov, Y.A., Yashunin, D.A.: Efficient and robust approximate nearest neighbor
search using hierarchical navigable small world graphs. IEEE Transactions on
Pattern Analysis and Machine Intelligence \textbf{42}(4), 824--836 (2020).
\url{https://doi.org/10.1109/TPAMI.2018.2889473}

\bibitem{ong2025routellm}
Ong, I., Almahairi, A., Wu, V., Chiang, W.-L., Wu, T., Gonzalez, J.E., Kadous,
M.W., Stoica, I.: RouteLLM: learning to route LLMs with preference data. In:
International Conference on Learning Representations (ICLR) (2025).
\url{https://doi.org/10.48550/arXiv.2406.18665}

\bibitem{pasupat2015wikitablequestions}
Pasupat, P., Liang, P.: Compositional semantic parsing on semi-structured tables.
In: Annual Meeting of the Association for Computational Linguistics (ACL) (2015).
\url{https://doi.org/10.3115/v1/P15-1142}

\bibitem{raasveldt2019duckdb}
Raasveldt, M., M\"{u}hleisen, H.: DuckDB: an embeddable analytical database. In:
ACM SIGMOD International Conference on Management of Data, pp. 1981--1984 (2019).
\url{https://doi.org/10.1145/3299869.3320212}

\bibitem{reimers2019sbert}
Reimers, N., Gurevych, I.: Sentence-BERT: sentence embeddings using Siamese
BERT-networks. In: Conference on Empirical Methods in Natural Language Processing
(EMNLP) (2019).
\url{https://doi.org/10.18653/v1/D19-1410}

\bibitem{talmor2021multimodalqa}
Talmor, A., Yoran, O., Catav, A., Lahav, D., Wang, Y., Asai, A., Ilharco, G.,
Hajishirzi, H., Berant, J.: MultiModalQA: complex question answering over text,
tables and images. In: International Conference on Learning Representations
(ICLR) (2021).
\url{https://doi.org/10.48550/arXiv.2104.06039}

\bibitem{wang2020minilm}
Wang, W., Wei, F., Dong, L., Bao, H., Yang, N., Zhou, M.: MiniLM: deep
self-attention distillation for task-agnostic compression of pre-trained
transformers. In: Advances in Neural Information Processing Systems (NeurIPS)
(2020).
\url{https://proceedings.neurips.cc/paper/2020/hash/3f5ee243547dee91fbd053c1c4a845aa-Abstract.html}

\bibitem{wilson1927}
Wilson, E.B.: Probable inference, the law of succession, and statistical
inference. Journal of the American Statistical Association \textbf{22}(158),
209--212 (1927). \url{https://doi.org/10.1080/01621459.1927.10502953}

\bibitem{yu2018spider}
Yu, T., Zhang, R., Yang, K., Yasunaga, M., Wang, D., Li, Z., Ma, J., Li, I.,
Yao, Q., Roman, S., Zhang, Z., Radev, D.: Spider: a large-scale human-labeled
dataset for complex and cross-domain semantic parsing and text-to-SQL task. In:
Conference on Empirical Methods in Natural Language Processing (EMNLP) (2018).
\url{https://doi.org/10.18653/v1/D18-1425}

\bibitem{zheng2023judging}
Zheng, L., Chiang, W.-L., Sheng, Y., Zhuang, S., Wu, Z., Zhuang, Y., Lin, Z.,
Li, Z., Li, D., Xing, E.P., Zhang, H., Gonzalez, J.E., Stoica, I.: Judging
LLM-as-a-judge with MT-Bench and Chatbot Arena. In: Advances in Neural
Information Processing Systems (NeurIPS), Datasets and Benchmarks Track (2023).
\url{https://proceedings.neurips.cc/paper_files/paper/2023/hash/91f18a1287b398d378ef22505bf41832-Abstract-Datasets_and_Benchmarks.html}

\bibitem{zhong2017seq2sql}
Zhong, V., Xiong, C., Socher, R.: Seq2SQL: generating structured queries from
natural language using reinforcement learning. arXiv preprint arXiv:1709.00103
(2017).
\url{https://doi.org/10.48550/arXiv.1709.00103}

\end{thebibliography}
\end{document}